\documentclass[10pt,conference]{IEEEtran}
\IEEEoverridecommandlockouts 

\usepackage{cite}
\usepackage{graphicx}
\usepackage{textcomp}
\usepackage[table]{xcolor}
\usepackage{booktabs}
\usepackage{pifont}
\usepackage{pgfplots}
\usepackage{pgfplotstable}
\pgfplotsset{compat=newest}
\usepackage{comment}
\usepackage{makecell}
\usepackage{multirow}
\usepackage{tabularx}
\usepackage[bookmarks=false]{hyperref}
\hypersetup{
    colorlinks = true,
    citecolor  = blue,
    linkcolor  = blue,
    urlcolor   = blue,
}
\usepackage{resizegather}
\usepackage[subrefformat=parens,farskip=0pt,justification=centering]{subfig}
\usepackage[labelsep=period,font=small]{caption}
\usepackage{url}
\usepackage{threeparttable}
\usepackage{physunits}
\usepackage[round-pad=false,round-mode=places,round-precision=2,group-separator={,},output-decimal-marker={.},per-mode=symbol]{siunitx}

\usepackage{amsthm}

\makeatletter
\newif\if@restonecol
\makeatother

\usepackage[linesnumbered,ruled,vlined]{algorithm2e}
\usepackage{algpseudocode}
\usepackage{amsmath,amsfonts,amssymb}
\SetKwRepeat{Do}{do}{while}
\SetAlgoInsideSkip{small}

\usepackage{amsthm}
\usepackage{cleveref}
\Crefformat{figure}{Fig.~#2#1#3}                           
\Crefname{subfigure}{Fig.}{Figs.}
\Crefname{figure}{Fig.}{Figs.}
\Crefformat{table}{TABLE~#2#1#3}                           
\Crefname{table}{TABLE}{TABLEs}

\usepackage{tikz}
\usepackage{enumitem}

\iftrue
    \setlist{leftmargin=12pt}
\fi

\graphicspath{{./graph/}{../}}

\usepackage[a4paper, left=24mm, right=20mm, textheight=239mm]{geometry}
\def\BibTeX{{\rm B\kern-.05em{\sc i\kern-.025em b}\kern-.08em
    T\kern-.1667em\lower.7ex\hbox{E}\kern-.125emX}}
\begin{document}

\title{
  \huge HarnessArch: An Agentic Framework for Requirement-driven Architecture Design and Exploration
}
%


\renewcommand{\IEEEauthorrefmark}[1]{\textsuperscript{#1}}
\author{
  \IEEEauthorblockN{Libo Shen\IEEEauthorrefmark{1},
    Rongliang Fu\IEEEauthorrefmark{1},
    Shuo Ren\IEEEauthorrefmark{1},
    Zhiyuan He\IEEEauthorrefmark{1},
    Wei Xuan\IEEEauthorrefmark{2},\\
    Zhenhua Zhu\IEEEauthorrefmark{3},
    Junying Huang\IEEEauthorrefmark{4},
    Xiaoming Chen\IEEEauthorrefmark{4}, Yu Wang\IEEEauthorrefmark{3}, and
    Tsung-Yi Ho\IEEEauthorrefmark{1}}
  \IEEEauthorblockA{\IEEEauthorrefmark{1}The Chinese University of Hong Kong\quad
    \IEEEauthorrefmark{2}Shenzhen University of Advanced Technology\\
    \IEEEauthorrefmark{3}Tsinghua University\quad
    \IEEEauthorrefmark{4}Institute of Computing Technology, Chinese Academy of Sciences}
}
\maketitle
\pagestyle{empty}
\thispagestyle{empty}

\begin{abstract}\label{abs}
Architecture design space exploration (DSE) typically assumes that experts
have already selected an architecture through its simulator and defined the search
problem. Automating these expert decisions remains challenging: direct generation with large language models (LLMs) struggles with routing among competing architecture families and constructing simulator-specific DSE workflows.
We present HarnessArch, a framework that translates natural-language design
requirements into concrete hardware configurations. It combines retrieved architectural knowledge with adversarial review to identify suitable architecture families and their simulator backends, then constructs their DSE
workflows using execution feedback to refine code and revise unsuitable selections.
The resulting workflows integrate Bayesian optimization with LLM proposals
informed by the requirements and search history to guide costly evaluations.
Experiments across three LLMs show that retrieval and adversarial review
improve requirement interpretation and candidate selection, while retrieval
and iterative feedback strengthen executable DSE construction. Search results
demonstrate earlier progress toward high-quality designs with LLM-assisted BO
and complementary architectural advantages across workloads. These findings
support the feasibility of translating user intent into executable architecture
exploration to identify hardware configurations that meet design requirements.
\end{abstract}

\section{Introduction}\label{sec:intro}

Specialized architectures adapt computation, memory, and dataflow to workload
needs~\cite{VTA-MM19,ESP-ICCAD20}. Alongside advances in agile
implementation~\cite{agile-dac20}, architecture selection and exploration
remain essential to meeting user requirements.

\begin{figure}[t]
  \centering
  \includegraphics[width=\linewidth]{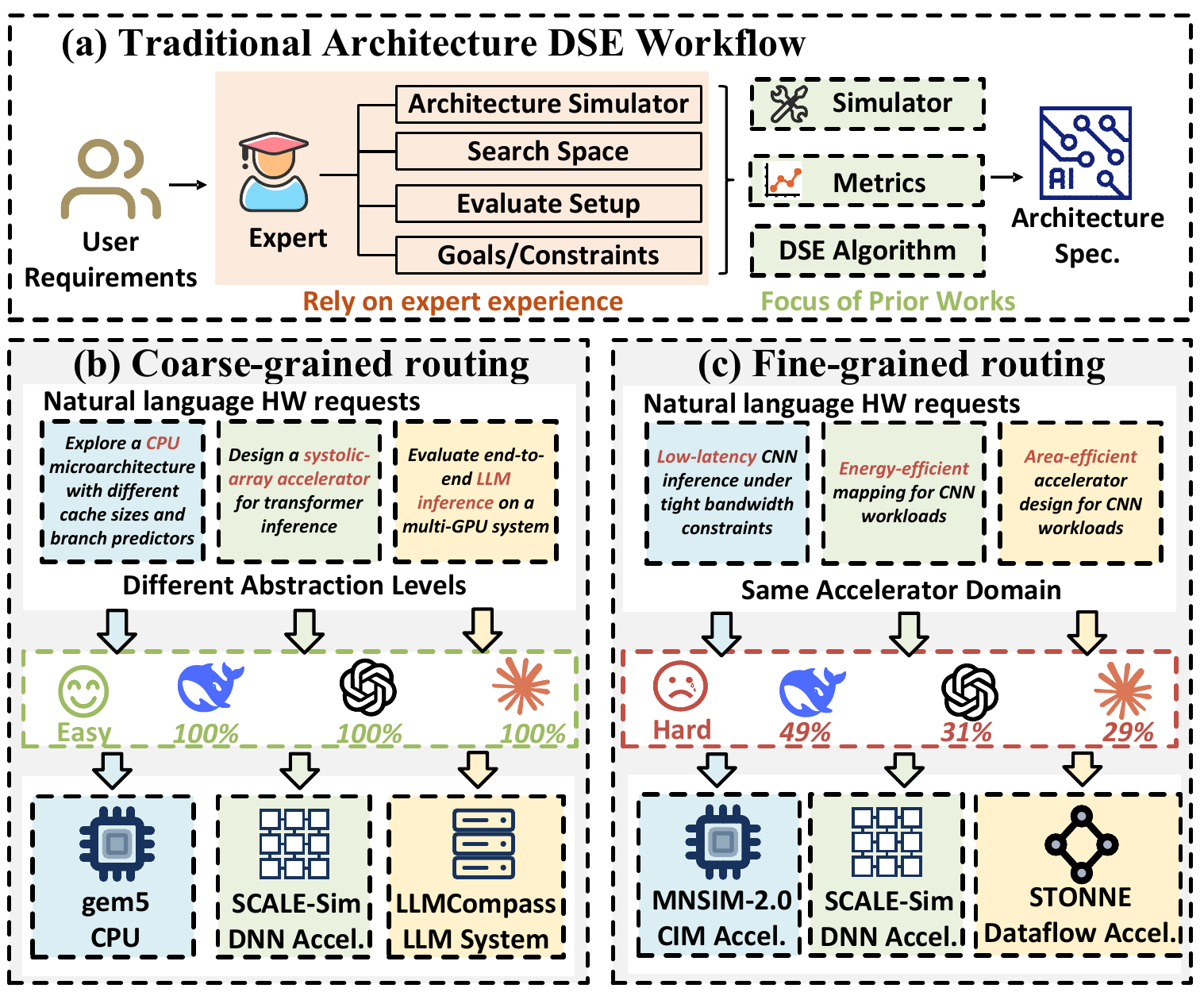}
  \caption{Motivation of HarnessArch.}
  \label{fig:motivation}
\end{figure}

Initial architecture selection often receives less attention than subsequent
DSE algorithms, which typically assume a specified design
problem~\cite{Arch-2021ICCAD-BOOM-Explorer,feng2022chiplet,
liu2025llmshare,caoyu-DSE}. Yet this preparation depends heavily on expertise in current practice. In \Cref{fig:motivation}(a), an architect interprets the workload and requirements, selects an appropriate architecture family and simulator backend, and defines search variables, evaluation, objectives, and constraints.

LLMs can automate parts of this process, including microarchitecture search,
simulator assistance, and RTL
generation~\cite{tang2025chatdse,fu2025gem5copilotaiassistant,yu2025spec2rtlagent}.
Extending this assistance to architecture-family selection, simulator routing, and DSE construction could connect user intent directly to hardware configurations.

Direct LLM generation nevertheless struggles with architecture selection.
Coarse-grained requests in \Cref{fig:motivation}(b) readily distinguish
CPU microarchitecture, accelerator design, and multi-GPU serving through
their abstraction levels~\cite{binkert2011gem5,scalesim-2025,
zhang2024isca-llmcompass}. In contrast, a CNN request can admit competing
systolic, reconfigurable-dataflow, and RRAM compute-in-memory
architectures~\cite{munoz2021stonne,zhu2023mnsim}. Identifying suitable
candidates requires architectural knowledge and interpretation of priorities;
\Cref{fig:motivation}(c) shows lower direct-generation accuracy in this setting.

Constructing DSE workflows requires mapping workloads and parameters to APIs,
enforcing constraints, extracting metrics, and integrating search. Large spaces
and expensive simulations
further motivate Bayesian optimization (BO)~\cite{wang2016-BO}. LLM-DSE~\cite{wang2025llmdse} and
LLAMBO~\cite{liu2024llambo} show how LLM domain knowledge can inform parameter selection and
candidate sampling, motivating additional
knowledge-guided proposals to improve BO's search efficiency.

HarnessArch connects these steps. Stage I uses retrieval-augmented generation
(RAG)~\cite{RAG} and adversarial review to interpret requirements and retain
suitable architectures represented by candidate simulators. Stage II constructs
their DSE workflows, using execution feedback to repair code or revise candidate selection.
Stage III supplements BO with LLM proposals based on requirements and search
history.

The contributions of this work are as follows.
\begin{itemize}
    \item We formulate requirement-driven architecture-family selection and DSE, translating natural-language design intent into candidate backends, objectives, constraints, and executable hardware design spaces.
    \item We develop HarnessArch, which combines retrieval-grounded adversarial reasoning, typed design contracts, and execution-guided workflow synthesis to connect semantic requirements with simulator-specific exploration.
    \item We demonstrate HarnessArch across 5 simulator backends and 3 LLMs, showing improved requirement compilation and executable workflow synthesis, while LLM-assisted BO enables faster early progress under limited search budgets.
\end{itemize}

\section{Preliminary and Motivation}
\label{sec:preliminary}

\subsection{LLMs for Architecture Design}

LLMs support natural-language architecture exploration at several levels.
ChatDSE targets microarchitecture parameters~\cite{tang2025chatdse}; gem5
Co-Pilot assists simulator use~\cite{fu2025gem5copilotaiassistant}; LUMINA and
LLM-DSE guide GPU and HLS exploration~\cite{zhang2026lumina,wang2025llmdse};
ChatNeuroSim addresses compute-in-memory deployment~\cite{lee2026chatneurosim};
and Spec2RTL-Agent generates RTL from specifications~\cite{yu2025spec2rtlagent}.
ArchAgent and Agentic Architect evolve microarchitectural policies using
specified evaluators~\cite{google2026archagent,blasberg2026agenticarchitect},
whereas CHIA provides composable, verified hardware/software design
loops~\cite{cui2026chia}. These advances motivate extending automation to
the earlier task of interpreting user requirements, choosing architectures
through their representative simulators, and constructing exploration problems.

\begin{figure*}[t]
    \centering
    \includegraphics[width=0.99\linewidth]{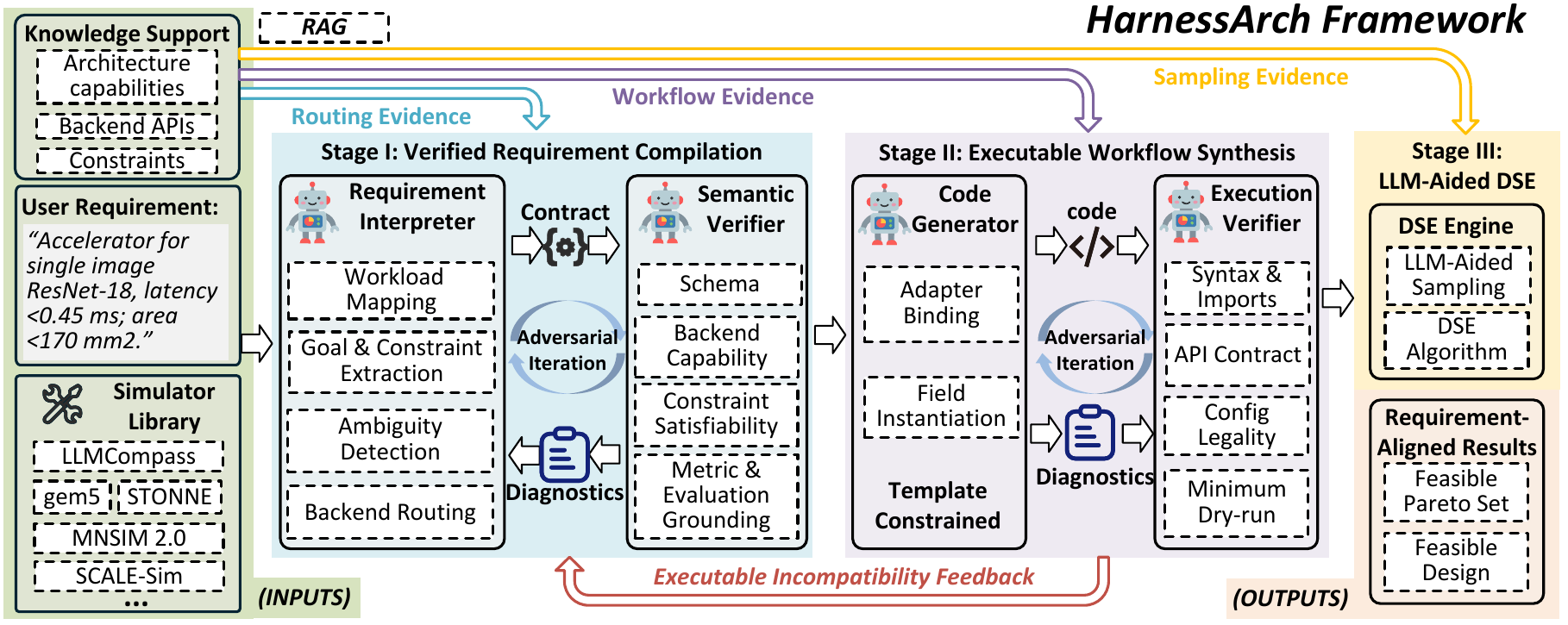}
    \caption{HarnessArch overview. Stage I interprets user requirements and selects candidate architectures through their simulators. Stage II constructs and validates executable DSE workflows, returning capability mismatches for candidate revision. Stage III explores hardware configurations using LLM-assisted BO and returns requirement-aligned designs. Each backend represents an architecture family. RAG supplies knowledge to Stages I, Stage II, and Stage III.}
    \vspace{-10pt}
    \label{fig:overview}
\end{figure*}

\subsection{Motivation for HarnessArch}

Early-stage chip design requires matching user intent to suitable architecture families and their simulator backends, followed by exploration of concrete configurations within the corresponding design spaces.
LLMs can interpret requirements and generate exploration code, but successful
automation also requires architectural knowledge and a means of keeping
generated decisions consistent with the original design task.

In \Cref{fig:motivation}(b), abstraction levels distinguish architectural
directions. In \Cref{fig:motivation}(c), systolic, reconfigurable-dataflow,
and compute-in-memory accelerators compete for the same workload. Routing among these architecture families requires relating their capabilities and trade-offs to workload objectives and constraints.
The lower direct-generation accuracy motivates retrieving relevant knowledge
and explicitly challenging unsupported interpretations. Once candidates are
selected, their simulator-specific interfaces and parameter rules introduce
another difficulty: an appropriate architectural choice must be translated
into a DSE program that faithfully implements the requirements and executes.

A harness maintains state, invokes tools, checks outputs, and feeds failures
back for revision. Stateful agent artifacts, agent--computer interfaces, and
self-refinement illustrate this control pattern~\cite{ning2026codeagentharness,
yang2024sweagent,madaan2023selfrefine}; Harness-Bench further shows that model
capability and harness configuration jointly affect performance~\cite{yao2026harnessbench}.
This suggests a framework that supplies architectural evidence, scrutinizes
requirement interpretations, and uses execution diagnostics to refine generated
exploration programs. BOOM-Explorer and LLM-DSE select parameters within
established design settings~\cite{Arch-2021ICCAD-BOOM-Explorer,wang2025llmdse}.
The preceding routing among architecture families and simulator backends, together with construction
of the corresponding DSE problem, create a further automation opportunity.
Addressing these linked decisions motivates HarnessArch as a route from
natural-language requirements to simulator-based hardware specification.

\section{Problem Formulation}
\label{sec:problem}

\subsection{Terminology}

Let $L$ denote the user's natural-language request and $W$ its workload.
The library $\mathcal M$ contains candidate simulators; each $m\in\mathcal M$
represents one architecture family in this study. The subset $\mathcal M_L$ contains backends whose represented architecture families support the workload and architectural requirements in $L$. 

For a candidate $m$, $\mathcal S_m$ denotes its design space and $x\in\mathcal S_m$
a hardware-parameter vector specifies a concrete architecture instance within that family. Membership in $\mathcal S_m$ specifies allowed
parameter choices; workload mapping and performance constraints can further
restrict feasibility. The vector $f_m(x)$ contains evaluated objective
values, such as latency, energy, and area, expressed in minimization form.
$\mathcal C_m$ denotes hard constraints, and $x\models\mathcal C_m$ means
that $x$ satisfies them. The preference $\rho$ specifies objective priorities
among feasible designs; $T$ bounds search attempts, including unsuccessful
candidate generation and evaluation.

The set $\mathcal F_m$ contains feasible designs $(m,x,f_m(x))$.
$\operatorname{ND}$ retains designs nondominated in objective space, yielding
the ideal Pareto set $\mathcal P^*$. Its observed approximation within budget
$T$ is $\widehat{\mathcal P}_T$. A selected design is denoted by
$d^\dagger=(m,x^\dagger)$, where $x^\dagger$ is its hardware configuration.

\subsection{Problem Formulation}

\noindent\textbf{Input:}\par
\noindent (1) A user request $L$, specifying workload, objectives, and constraints.\\
(2) A candidate simulator library $\mathcal M$, with each backend representing an architecture family and exposing a corresponding design space.\\
(3) A search-attempt budget $T$.

\smallskip
\noindent\textbf{Output:}\par
\noindent An observed feasible Pareto set $\widehat{\mathcal P}_T$ of
designs $(m,x,f_m(x))$. When $\rho$ determines a preferred design, the output
also includes $d^\dagger=(m,x^\dagger)$, where \(m\) identifies the selected architecture family and backend, and \(x^\dagger\) specifies its concrete hardware configuration.

\smallskip
\noindent\textbf{Constraints:}\par
\noindent (1) The selected candidate $m\in\mathcal M$ must support the workload and architectural requirements in $L$.\\
(2) Its configuration must satisfy $x\in\mathcal S_m$ and all hard constraints $\mathcal C_m$, including stated performance bounds.\\
(3) Objectives compared across candidates must share metric definitions and evaluation assumptions.\\
(4) Exploration must remain within budget $T$.

\smallskip
\noindent\textbf{Goal:}\par
\noindent Find feasible designs that best satisfy the objectives in $L$.
The ideal multi-objective target over $\mathcal M_L$ is
\begin{equation}
\begin{aligned}
\mathcal P^*&=\operatorname{ND}\!\bigcup_{m\in\mathcal M_L}\mathcal F_m,\\
\mathcal F_m&=\{(m,x,f_m(x)):x\in\mathcal S_m,\ x\models\mathcal C_m\}.
\end{aligned}
\label{eq:problem}
\end{equation}
Within $T$ search attempts, $\rho$ guides selection from $\widehat{\mathcal P}_T$.
An empty observed set means
that no feasible design was found within the search budget.

\section{Method}
\label{sec:method}

\subsection{Overview of HarnessArch}

\Cref{fig:overview} presents HarnessArch, which translates natural-language
requirements into hardware configurations through simulator-based exploration.
Given a request and a simulator library, Stage I interprets the workload,
objectives, and constraints, selects suitable candidates, and records each
design problem in a requirement contract. Stage II converts these contracts
into executable DSE workflows that generate configurations, invoke simulators,
and extract metrics. Adversarial review refines interpretations and code;
execution feedback repairs workflows or returns capability mismatches for
candidate revision. Stage III searches the resulting spaces with LLM-assisted
BO, producing a feasible Pareto set and, when requirements resolve the
trade-off, a selected architecture and its hardware parameters.

To support interpretation and workflow construction, RAG retrieves evidence
from knowledge base $\mathcal K$, containing architecture descriptions,
simulator documentation, parameter constraints, and adapter specifications.
Architectural capabilities inform candidate selection, while API and parameter
knowledge guides code generation. Diagnostics refine retrieval queries during
revision. The requirement contract carries the workload, candidate, design
space, objectives, constraints, and metric definitions between these steps.

\subsection{Stage I: Verified Requirement Compilation}

\subsubsection{Requirement Interpreter}

The interpreter extracts workload $W$, objectives, hard constraints, and
preference $\rho$ from $L$. For each eligible candidate $m\in\mathcal M$, it proposes
a contract
\begin{equation}
\hat I_m=(W,m,\hat{\mathcal S}_m,\hat{\mathcal C}_m,
\hat{\mathcal O}_m,\hat\rho,\hat{\mathcal D}_m),
\label{eq:typedcontract}
\end{equation}
Here hats denote compiled interpretations of the request.
$\hat{\mathcal O}_m$ specifies objective metrics and directions, and
$\hat{\mathcal D}_m$ specifies metric definitions, units, and evaluation
boundaries. Ambiguity that changes workload or objective meaning requires
clarification. Search-space restrictions must follow the request or supported
architectural constraints.

Requests fall into three classes:
\begin{enumerate}[label=(\arabic*),leftmargin=*,nosep]
    \item \textbf{Explicit architecture requests.} A named architecture, such
    as CPU or compute-in-memory, can identify a single candidate in the library.
    \item \textbf{Qualitative optimization requests.} An optimization direction is given without naming an architecture family. Architectural knowledge is used to rank compatible backends and retain plausible candidates, rather than making an irrevocable selection before numerical evaluation.
    \item \textbf{Numerical threshold requests.} Numerical limits are given
    without naming an architecture. Multiple candidates may satisfy them and
    remain eligible for simulation.
\end{enumerate}
These classes respectively induce architecture-family restriction, knowledge-guided candidate ranking, and feasibility-preserving candidate retention. In all cases, Stage I determines an eligible backend set rather than numerical optimality.

Admission retains at most $K$ candidates for execution using request priorities and capability evidence. This ranking controls exploration cost rather than asserting numerical superiority; deferred candidates remain eligible for later admission.

Let $\mathcal M_{\mathrm{elig}}$ be the compiled eligible set,
$\mathcal M_{\mathrm{exec}}$ the admitted set under cap $K$, and
$\mathcal M_{\mathrm{run}}$ the candidates with verified workflows. Then
\begin{equation}
\mathcal M_{\mathrm{run}}\subseteq\mathcal M_{\mathrm{exec}}
\subseteq\mathcal M_{\mathrm{elig}}\subseteq\mathcal M,
\quad |\mathcal M_{\mathrm{exec}}|\leq K.
\end{equation}
All eligible candidates are admitted when their count is within $K$;
otherwise, ranking determines the evaluated subset.

\begin{algorithm}[t]
\small
\KwIn{Request $L$, libraries $\mathcal M,\mathcal K$, templates $\mathcal T$, cap $K$, revision limits}
\KwOut{Executable contracts/workflows $\mathcal V$ and diagnostics}
$\mathcal V\leftarrow\emptyset$; $D\leftarrow\emptyset$\;
\For{each permitted compilation pass}{
  $E_{\mathrm I}\leftarrow\textsc{Retrieve}(\mathcal K,L,D)$\;
  $Q\leftarrow\textsc{InterpretAndVerify}(L,\mathcal M,E_{\mathrm I},D)$\;
  \If{$Q$ requires clarification or has no accepted candidate}{\Return{diagnostics}\;}
  Retain unchanged workflows; admit untried contracts up to cap $K$\;
  $D\leftarrow\emptyset$\;
  \ForEach{newly admitted contract $\hat I_m$}{
    $E_{\mathrm{II}}\leftarrow\textsc{Retrieve}(\mathcal K,L,\hat I_m)$\;
    $(G_m,z_m)\leftarrow\textsc{GenerateAndVerify}(\hat I_m,\mathcal T_m,E_{\mathrm{II}})$\;
    Retain accepted $(m,\hat I_m,G_m)$ in $\mathcal V$; add evidenced candidate incompatibilities to $D$\;
  }
  \If{$D=\emptyset$}{\textbf{break}\;}
}
\Return{$\mathcal V$ and unresolved diagnostics}\;
\caption{Retrieval-grounded compilation and workflow verification.}
\label{alg:grounding}
\end{algorithm}

\subsubsection{Semantic Verifier}

The verifier checks workload fidelity, capability support, constraint
preservation, and justified exclusions against the request and retrieved
evidence. Deterministic checks enforce schema, domains, units, and static
consistency; numerical feasibility remains unresolved. Let $R_m\in[0,1]$
be the semantic review score under a fixed rubric and $h_{\mathrm I}(m)$
indicate that all mandatory checks pass and no blocking issue remains.
With review threshold $\tau_R$, acceptance requires
\begin{equation}
\operatorname{Accept}_{\mathrm I}(m)=
h_{\mathrm I}(m)\land[R_m\geq\tau_R].
\label{eq:reqscore}
\end{equation}
Evidence-supported diagnostics drive bounded revisions, and accepted
interpretations become typed contracts. Semantic confidence cannot override
a failed mandatory check.

Adversarial review uses knowledge and constraints to expose unsupported choices,
omissions, and inconsistencies, directing correction beyond independent
generation without feedback or general self-revision.

\subsection{Stage II: Executable Workflow Synthesis}

\subsubsection{Template-constrained Code Generator}

For each admitted candidate, the generator combines $\hat I_m$, retrieved
workflow evidence, and template $\mathcal T_m$ into a script $G_m$.
Adapter binding in \Cref{fig:overview} connects the simulator interface to
the supplied optimizer. Generation instantiates workload, search-space,
constraint, and metric specifications while preserving the search procedure.

\subsubsection{Execution Verifier and feedback}

The verifier checks syntax, imports, APIs, configuration legality, contract
preservation, and a minimum execution probe. The reviewer uses workflow evidence
to assess the same obligations. Acceptance requires mandatory checks and a
semantic-review threshold; the probe establishes readiness, not DSE feasibility.

Implementation errors, such as incorrect simulator API calls, return to the generator for repair; capability mismatches, such as a required workload operator that the selected simulator cannot model, return to Stage I for candidate reassessment or replacement. Changed contracts are
reverified, while unchanged workflows are retained. Execution feedback guides local code repair and revisits candidate selection when a mismatch with the required simulator capabilities is identified. Algorithm~\ref{alg:grounding} summarizes this refinement process.



\begin{algorithm}[t]
\small
\KwIn{Ready workflows $\mathcal V$, budgets $\{T_m\}$, preference $\hat\rho$}
\KwOut{Observed Pareto front and preference-aligned design, or status}
\If{$\mathcal V=\emptyset$}{\Return{workflow diagnostics}\;}
\ForEach{$(m,\hat I_m,G_m)\in\mathcal V$}{
  Initialize history $\mathcal H_m$ within budget $T_m$\;
  \While{budget remains and stopping conditions are unmet}{
    Form BO and LLM proposals by \Cref{eq:hybridproposal}\;
    Count attempted candidates; evaluate parsed configurations in $\mathcal S_m$ and record outcomes in $\mathcal H_m$\;
  }
  Extract measured feasible designs $\widehat{\mathcal F}_m$\;
}
\If{metrics are incomparable}{\Return{separate backend fronts}\;}
$\widehat{\mathcal P}_T\leftarrow\operatorname{ND}\bigcup_m\widehat{\mathcal F}_m$\;
\Return{front and representative if resolved by $\hat\rho$; otherwise the corresponding status}\;
\caption{LLM-aided BO across executable candidates.}
\label{alg:hybrid_dse}
\end{algorithm}

In Algorithm~\ref{alg:grounding}, $Q$ is the proposed contract collection,
$D$ the diagnostics, $E_{\mathrm I},E_{\mathrm{II}}$ the retrieved evidence,
and $z_m$ the workflow verification outcome. The routines encapsulate
adversarial revision and diagnostic-driven retrieval.
Ready candidates are $\mathcal M_{\mathrm{run}}=\{m:(m,\hat I_m,G_m)\in\mathcal V\}$;
both stages preserve the original requirement through evidence-supported repair.

Large design spaces and CPU-based simulation with limited acceleration make
evaluation expensive. RAG, adversarial review, and feedback in Stages I and II
screen candidate suitability and repair workflows before Stage III, reducing
avoidable evaluations while retaining plausible alternatives. Numerical
feasibility still requires simulation.

\subsection{Stage III: Verified LLM-Aided DSE}

The large number of design configurations and the cost of simulator evaluations motivate using BO as a suitable approach for architecture DSE~\cite{Arch-2021ICCAD-BOOM-Explorer}. BO guides sampling through a surrogate learned from numerical observations, but does not explicitly incorporate architectural knowledge or the semantic context of user requirements. We therefore supplement BO with configurations proposed by an LLM using retrieved domain knowledge, user requirements, and search history. This combines BO’s data-driven sampling with knowledge-guided proposals to improve search efficiency.

For each candidate, a Gaussian-process model uses its history $\mathcal H_m$
to propose $x_m^{\mathrm{bo}}$ through hypervolume-based (HV) acquisition. The LLM
adds one configuration through $\pi_{\mathrm{llm}}$, conditioned on the
requirement contract and the same history.
$\operatorname{ParseUnique}$ retains parsed, unique configurations in
$\mathcal S_m$, producing
\begin{equation}
X_m=\operatorname{ParseUnique}\!\left(
\{x_m^{\mathrm{bo}},\pi_{\mathrm{llm}}(\hat I_m,\mathcal H_m)\}
\right).
\label{eq:hybridproposal}
\end{equation}
Malformed LLM output yields no configuration and is rejected before simulation.
A parsed configuration in $\mathcal S_m$ can still violate workload mapping
or measured-performance constraints in $\mathcal C_m$; it is then infeasible.
Failures without objective measurements supply diagnostics, not surrogate
values. Initialization supplies observations for fitting. Simulator observations update a separate surrogate for each architecture.



Algorithm~\ref{alg:hybrid_dse} evaluates configurations under consistent workload and PPA assumptions (under comparable workloads, precision, technology, units, and accounting boundaries) and aggregates feasible designs into a Pareto set. The framework then identifies hardware configurations that satisfy the user’s constraints and optimization goals, returning the Pareto set when multiple trade-offs remain.

\begin{table}[h]
\centering
\caption{Proposed bounded native-parameter search spaces.}
\label{tab:search-spaces}
\footnotesize
\setlength{\tabcolsep}{4pt}
\renewcommand{\arraystretch}{1.18}
\begin{tabularx}{\columnwidth}{@{}lXr@{}}
\toprule
\textbf{Simulator} & \textbf{Architecture type} & \textbf{Space size}$^{*}$\\
\midrule
SCALE-Sim & Systolic-array accelerator & $4.76\!\times\!10^{11}$\\
LLMCompass & GPU / LLM inference system & $1.69\!\times\!10^{13}$\\
gem5 & Out-of-order CPU / caches & $1.81\!\times\!10^{16}$\\
STONNE & Reconfigurable dataflow / systolic & $6.02\!\times\!10^{5}$\\
MNSIM-2.0 & RRAM compute-in-memory & $1.37\!\times\!10^{16}$\\
\bottomrule
\end{tabularx}
\parbox{\columnwidth}{\scriptsize $^{*}$Counts under specified parameter bounds and architecture templates.}
\end{table}
\section{Experimental Results}\label{sec:experiment}

\subsection{Evaluation Setup}

\begin{figure}
    \centering
    \subfloat[Stage I: requirement compilation]{%
        \includegraphics[width=0.99\linewidth]{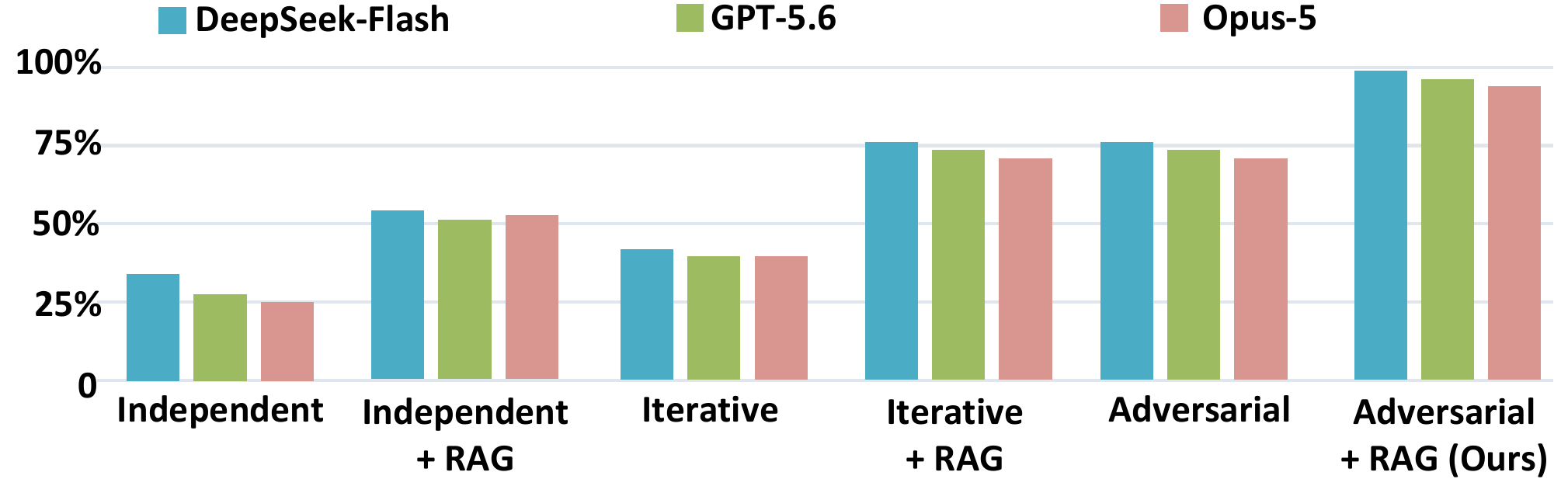}%
    }\\[3pt]
    \subfloat[Stage II: workflow synthesis]{%
        \includegraphics[width=0.99\linewidth]{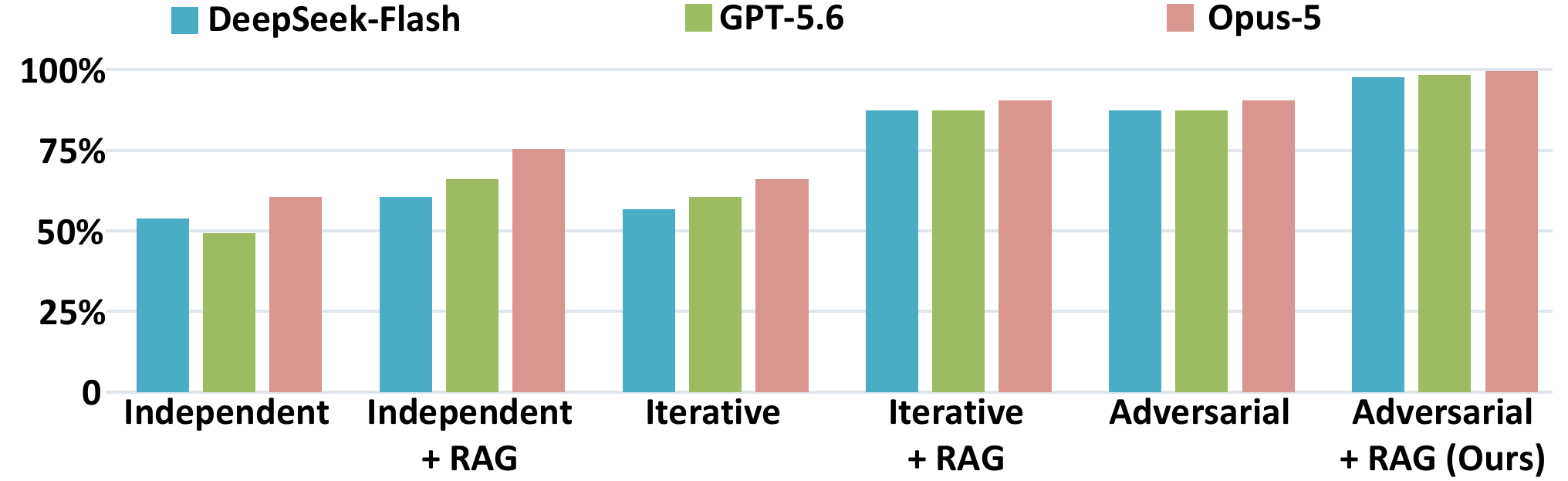}%
    }
    \caption{Stage I and Stage II comparisons on 45 requests per stage.
    Adversarial+RAG denotes HarnessArch.
    All methods use \textbf{five generation rounds}. Stage II accuracy measures
    whether the final generated code runs successfully.}
    \label{fig:verification_scores}
\end{figure}

\begin{table}[t]
\caption{Stage I and II token usage (k tokens).}
\label{tab:stage12-token-pilot}
\setlength{\tabcolsep}{3pt}
\renewcommand{\arraystretch}{1.12}
\begin{tabularx}{\columnwidth}{@{}lXrrr@{}}
\toprule
Stage & Method & Input & Output & Total\\
\midrule
I & Independent & 3.005 & 3.670 & 6.675\\
 & Independent+RAG & 14.870 & 14.420 & 29.290\\
 & Iterative & 3.005 & 10.325 & 13.330\\
 & Iterative+RAG & 14.870 & 19.950 & 34.820\\
 & Adversarial & 8.635 & 31.170 & 39.805\\
\rowcolor{green!12}
 & \textbf{Adversarial+RAG} & \textbf{32.480} & \textbf{69.635} & \textbf{102.115}\\
\midrule
II & Independent & 6.010 & 45.704 & 51.714\\
 & Independent+RAG & 12.845 &  59.206  & 72.051\\
 & Iterative & 21.437 & 44.303 & 65.740\\
 & Iterative+RAG & 25.178 & 58.686 & 83.868\\
 & Adversarial & 51.367 & 87.332 & 138.699\\
\rowcolor{green!12}
 & \textbf{Adversarial+RAG} & \textbf{71.451} & \textbf{97.296} & \textbf{168.747}\\
\bottomrule
\end{tabularx}
\end{table}

We select five simulators to represent candidate architectures:
SCALE-Sim~\cite{scalesim-2025}, LLMCompass~\cite{zhang2024isca-llmcompass},
gem5~\cite{binkert2011gem5}, STONNE~\cite{munoz2021stonne}, and
MNSIM-2.0 (referred to as MNSIM hereafter)~\cite{zhu2023mnsim}, with the library continuing to expand. \Cref{tab:search-spaces} summarizes bounded native-parameter search spaces for these simulators.
SCALE-Sim and STONNE provide cycle-accurate simulation of systolic and
flexible-dataflow execution. SCALE-Sim has been compared with TPU v4
measurements~\cite{dang2026scalesimtpu}; STONNE reports 0.14--3.10\%
cycle-count error (1.53\% mean) against MAERI, SIGMA, and TPU RTL~\cite{munoz2021stonne}. gem5
provides detailed timing and full-system CPU models with real-platform
accuracy studies~\cite{butko2012accuracy-gem5}. LLMCompass reports 10.9\% operator-level and
4.1\% end-to-end LLM latency error against A100, MI210, and TPUv3~\cite{zhang2024isca-llmcompass}, while
MNSIM-2.0 reports 3.8--5.5\% error against fabricated SRAM- and RRAM-PIM
macros~\cite{zhu2023mnsim}. \textbf{Evaluations use aligned process technology and memory assumptions.}
We evaluate Stage I requirement compilation and Stage II workflow synthesis on
45 requests each. For \textbf{DeepSeek-Flash}, \textbf{GPT-5.6}, and \textbf{Opus-5}, we compare independent
sampling, ordinary self-revision, and adversarial reviewer--generator iteration,
with and without RAG. Every method has a budget of 5 generation rounds.
Stage I measures compilation accuracy; Stage II measures final-code
runnability. Reviewer calls and retrieved context affect token usage.
For fairness, RAG excludes benchmark workload content and reference answers;
workloads enter through user requests. Both roles share retrieved evidence.

Requests are grounded in published design studies~\cite{li2016efficient-gem5,
bai2023archexplorer-gem5,loong2024rnc-mnsim,zhu2023pimhls-mnsim,
amin2024multiobjective-mnsim,sun2023gibbon-mnsim,amin2025crossnas-mnsim,
liu2025llmshare}. They cover single and multiple objectives, explicit
architectures, qualitative preferences, and numerical constraints, with one
or multiple compatible backends. Each request is executed and calibrated with
simulators to establish a reference for accuracy assessment. In \Cref{tab:stage12-token-pilot}, we report DeepSeek-Flash average token usage in 5 rounds.

We separately assess search efficiency
on different workloads \& backends \& seeds using LLM+BO, pure BO, NSGA-II, and LLM-only, with
DeepSeek-Flash for both LLM-based methods. We then evaluate Stage III
cross-architecture results using LLM+BO on AlexNet, ResNet-18, and VGG16.

\subsection{Stage I: Verified Requirement Compilation}

\Cref{fig:verification_scores}(a) shows that iteration improves on independent
generation, and adversarial review further improves the no-RAG results.
RAG benefits every strategy; adversarial+RAG ranks highest for all three models.
Retrieval addresses missing capability knowledge, while review checks whether
architecture choices and constraints follow from that evidence. DeepSeek-Flash leads, but
the consistent improvement across models supports combining knowledge grounding
with consistency checks. Accuracy concerns whether the selected candidates
and formalized constraints match the reference request; their achievable PPA
is subsequently determined by DSE.

\begin{figure}[t]
    \centering
    \includegraphics[width=0.99\linewidth]{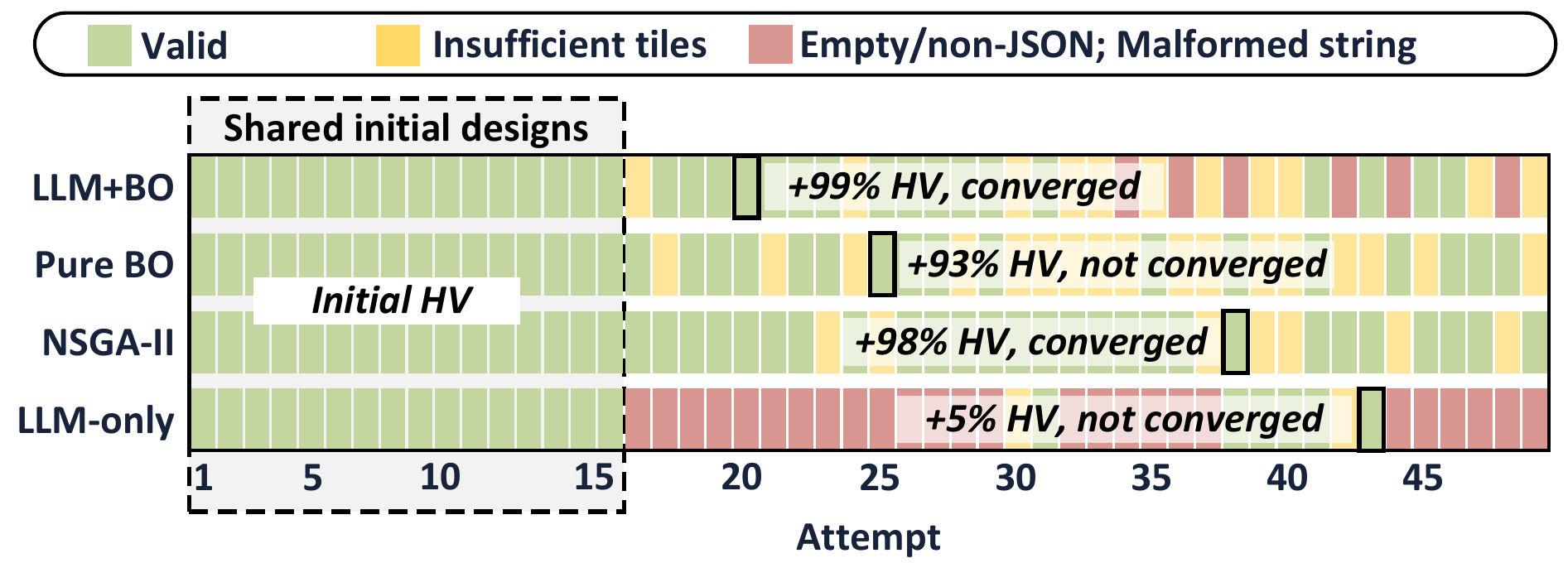}
    \caption{Search algorithm comparison: outcomes and
    observed HV progress over the first 50 attempts, including
    16 shared initial candidates. Malformed outputs fail before simulation;
    insufficient tiles indicate workload-mapping infeasibility.}
    \label{fig:DSE-Algorithms}
\end{figure}

\subsection{Stage II: Executable Workflow Synthesis}

In \Cref{fig:verification_scores}(b), independent+RAG trails feedback-based
methods, consistent with the need to correct errors after generation.
Feedback without RAG also falls short: revision benefits from simulator API
and parameter knowledge to resolve execution errors. 
Opus-5 leads independent synthesis, whereas
DeepSeek-Flash leads Stage I, showing distinct model strengths.
Overall, the performance trend broadly follows the token usage in \Cref{tab:stage12-token-pilot}. This suggests that, \textbf{under the same number of generation rounds, methods that elicit greater token usage tend to better exploit the LLM's capabilities.}


\subsection{Search Algorithm Efficiency}
\label{sec:search-efficiency}

BO uses independent exact Gaussian-process surrogates for the  objectives,
implemented with BoTorch's MixedSingleTaskGP~\cite{balandat2020botorch}. Objectives are
standardized and hyperparameters fitted by marginal likelihood. Acquisition
uses qLogNEHVI, the numerically stable log formulation of noisy expected
hypervolume improvement~\cite{daulton2021nehvi,ament2023logei}, evaluated with
$q=1$ over untried discrete candidates. After initialization, LLM+BO proposes
one BO and one LLM candidate per batch; BO-only and LLM-only propose two from
their respective sources. NSGA-II~\cite{deb2002nsga2} uses a population of 16,
two offspring, simulated-binary crossover ($\eta=15$), polynomial mutation
($\eta=20$), and rounding to discrete indices.

\Cref{fig:DSE-Algorithms} compares four methods on MNSIM for 3 different requests over 100 attempts, displaying the first 50 average results. Identical initialization with 16
configurations and observations ensures the same initial front and HV.
Percentages indicate recovery of the best observed post-initial HV gain;
malformed LLM outputs and infeasible mappings also consume attempts.

LLM+BO recovers about 99\% by attempt 21, while BO reaches 93\% by attempt
25 and remains below 99\% throughout the displayed interval. NSGA-II reaches
a slightly higher HV at attempt 36. LLM-only produces many malformed outputs,
recovering about 6\% by attempt 50. LLM+BO thus reaches near-best quality
earliest in this experiment.

The spaces in \Cref{tab:search-spaces} motivate sample-efficient black-box
search. BO exploits observed responses, while LLM proposals incorporate
requirement semantics. Their complementarity improves early progress in this
study, supporting efficient use of a limited simulation-attempt budget.

\subsection{Stage III: Cross-Architecture DSE and LLM Usage}

\begin{figure}[t]
    \centering
    \subfloat[AlexNet]{\begin{minipage}[c][3.35cm][c]{.48\linewidth}\includegraphics[width=\linewidth]{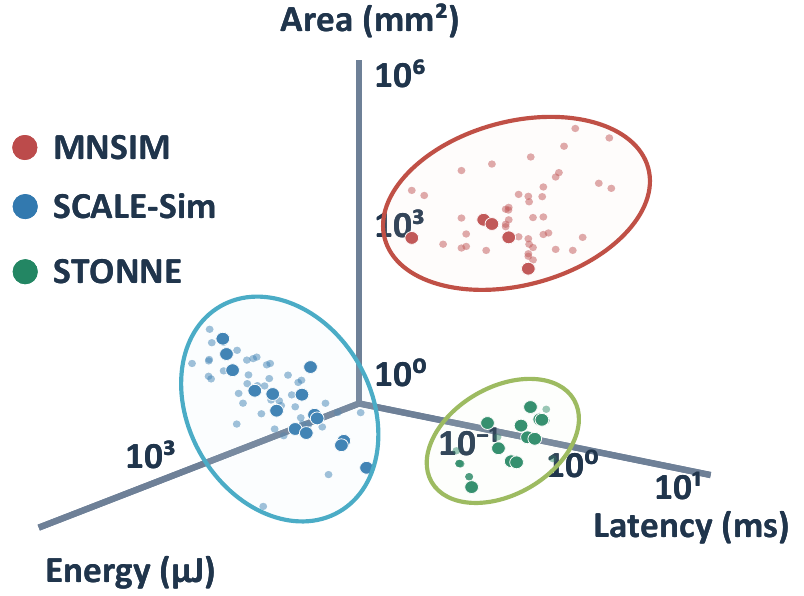}\end{minipage}}
    \hfill
    \subfloat[ResNet-18]{\begin{minipage}[c][3.35cm][c]{.48\linewidth}\includegraphics[width=\linewidth]{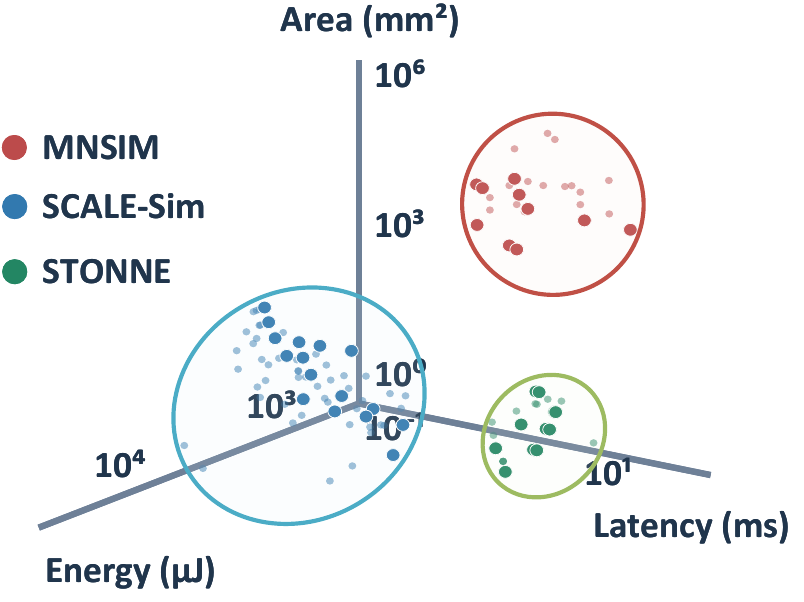}\end{minipage}}\\[2pt]
    \subfloat[VGG16]{\begin{minipage}[c][3.8cm][c]{.48\linewidth}\includegraphics[width=\linewidth]{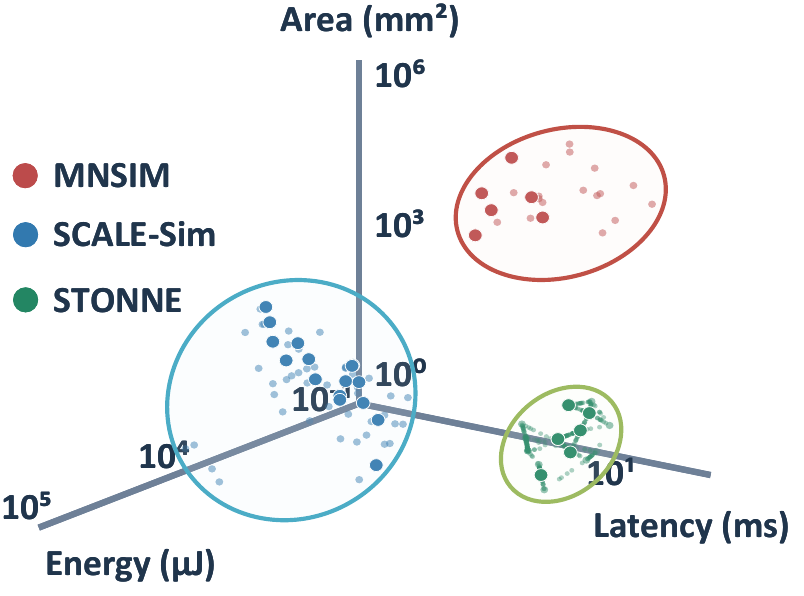}\end{minipage}}
    \hfill
    \subfloat[Observed HV and token cost]{%
      \begin{minipage}[c][3.8cm][c]{.48\linewidth}
      \centering\scriptsize
      \setlength{\tabcolsep}{1pt}
      \renewcommand{\arraystretch}{1.0}
      \begin{tabular}{@{}llrr@{}}
      \toprule
      Workload & Backend & HV$\uparrow$ & Tokens (k)\\
      \midrule
      AlexNet & MNSIM & \textbf{1.1446} & 508.8\\
       & SCALE-Sim & 1.0121 & 560.3\\
       & STONNE & 1.0125 & 505.2\\
      \midrule
      ResNet-18 & MNSIM & \textbf{1.1279} & 502.7\\
       & SCALE-Sim & 1.1193 & 563.9\\
       & STONNE & 1.0740 & 502.5\\
      \midrule
      VGG16 & MNSIM & 1.1038 & 499.3\\
       & SCALE-Sim & \textbf{1.1191} & 544.6\\
       & STONNE & 0.9394 & 498.6\\
      \bottomrule
      \end{tabular}
      \end{minipage}%
    }
    \caption{Simulator-based design validation: observed Pareto fronts and DeepSeek-Flash usage. HV uses pooled linear min--max scaling per workload and reference $(1.05,1.05,1.05)$.}
    \label{fig:cross-architecture-pareto}
\end{figure}

Using LLM+BO with DeepSeek-Flash, we validate that the generated workflows
produce feasible designs and assess which candidate architectures satisfy
different design goals.
All three axes in \Cref{fig:cross-architecture-pareto}(a)--(c) are minimized.
Across workloads, SCALE-Sim reaches lower latency, supporting latency-oriented
requests; STONNE occupies a smaller-area region, supporting tight area limits.
MNSIM attains low energy but substantially larger area, suiting energy-oriented
requests when area permits. These trends are consistent with local reuse in
systolic arrays, compact reconfigurable fabrics, and reduced weight movement
in RRAM compute-in-memory, respectively; memory and peripheral overheads
shape their trade-offs. Panel (d) reports Stage III DeepSeek-Flash context-token usage, including reasoning, ranging from 498.6k to 563.9k per workload–simulator run, with similar consumption across backends.

The distinct fronts support requirement-dependent selection. Under the reported
normalization, MNSIM has greater joint HV coverage for AlexNet and ResNet-18,
and SCALE-Sim for VGG16. These are promising multi-objective candidates,
also validate the feasibility of HarnessArch.

\section{Conclusion}\label{sec:conclusion}
HarnessArch addressed the gap between natural-language design intent and executable architecture exploration. Results support RAG-grounded adversarial interpretation, execution-guided workflow repair, and LLM+BO for early search efficiency. Complementary PPA advantages show candidate prioritization must reflect workload and user priorities, while final choices require numerical evaluation. The key is to separate semantic reasoning from numerical judgment: LLMs translate intent and guide exploration, while explicit contracts and simulator evidence determine acceptable designs.

\bibliographystyle{IEEEtran}
\bibliography{ref/Top-sim,ref/refs}

\end{document}